\pdfoutput=1
\documentclass[12pt,a4paper]{article}

\usepackage{ifthen} 
\newboolean{pdflatex}
\setboolean{pdflatex}{true} 

\newboolean{articletitles}
\setboolean{articletitles}{true} 

\newboolean{uprightparticles}
\setboolean{uprightparticles}{false} 

\def\paperauthors{LHCb collaboration} 
\def\paperasciititle{A novel search for New Physics with an angular analysis of semileptonic B decays} 
\def\papertitle{A novel search for New Physics with an angular analysis of semileptonic $B$ decays} 
\def\paperkeywords{{High Energy Physics}, {LHCb}} 
\def\papercopyright{\the\year\ CERN for the benefit of the LHCb collaboration} 
\def\paperlicence{CC BY 4.0 licence}
\def\paperlicenceurl{https://creativecommons.org/licenses/by/4.0/}

\newif\ifEnableSectionTOCLinks
\EnableSectionTOCLinksfalse 

\usepackage[top=1in, bottom=1.25in, left=1in, right=1in]{geometry}

\usepackage{microtype}
\usepackage{lineno}  
\usepackage{xspace} 
\usepackage{caption} 

\usepackage{graphicx}  
\usepackage{color}
\usepackage{colortbl}
\graphicspath{{./figs/}} 

\usepackage{amsmath} 
\usepackage{amssymb}
\usepackage{amsfonts}
\usepackage{upgreek} 

\newcommand*\patchAmsMathEnvironmentForLineno[1]{%
\expandafter\let\csname old#1\expandafter\endcsname\csname #1\endcsname
\expandafter\let\csname oldend#1\expandafter\endcsname\csname
end#1\endcsname
 \renewenvironment{#1}%
   {\linenomath\csname old#1\endcsname}%
   {\csname oldend#1\endcsname\endlinenomath}%
}
\newcommand*\patchBothAmsMathEnvironmentsForLineno[1]{%
  \patchAmsMathEnvironmentForLineno{#1}%
  \patchAmsMathEnvironmentForLineno{#1*}%
}
\AtBeginDocument{%
\patchBothAmsMathEnvironmentsForLineno{equation}%
\patchBothAmsMathEnvironmentsForLineno{align}%
\patchBothAmsMathEnvironmentsForLineno{flalign}%
\patchBothAmsMathEnvironmentsForLineno{alignat}%
\patchBothAmsMathEnvironmentsForLineno{gather}%
\patchBothAmsMathEnvironmentsForLineno{multline}%
\patchBothAmsMathEnvironmentsForLineno{eqnarray}%
}

\usepackage[pdftex,
            pdfauthor={\paperauthors},
            pdftitle={\paperasciititle},
            pdfkeywords={\paperkeywords}]{hyperref}
\usepackage{hyperxmp}
\hypersetup{
    pdfcopyright={Copyright (C) \papercopyright},
    pdflicenseurl={\paperlicenceurl}
}

\usepackage[colorinlistoftodos,textsize=scriptsize]{todonotes}

\usepackage[bottom,flushmargin,hang,multiple]{footmisc}

\usepackage[all]{hypcap} 

\usepackage{xspace} 
\usepackage{upgreek}

\def\lhcb   {\mbox{LHCb}\xspace}

\def\belle  {\mbox{Belle}\xspace}

\def\MagUp {\mbox{\em Mag\kern -0.05em Up}\xspace}

\ifthenelse{\boolean{uprightparticles}}%
{

 \def\Pmu         {\ensuremath{\upmu}\xspace}                 
 \def\Pnu         {\ensuremath{\upnu}\xspace}                 
                  
 \def\Ppi         {\ensuremath{\uppi}\xspace}

 \def\Ptau        {\ensuremath{\uptau}\xspace}

 \def\PDelta      {\ensuremath{\Delta}\xspace}                 
 \def\PXi         {\ensuremath{\Xi}\xspace}                 
 \def\PLambda     {\ensuremath{\Lambda}\xspace}                 
 \def\PSigma      {\ensuremath{\Sigma}\xspace}                 
 \def\POmega      {\ensuremath{\Omega}\xspace}                 
 \def\PUpsilon    {\ensuremath{\Upsilon}\xspace}
 \let\oldPi\Pi
 \def\PPi         {\ensuremath{\oldPi}\xspace}

 \def\PB      {\ensuremath{\mathrm{B}}\xspace}                 
 \def\PD      {\ensuremath{\mathrm{D}}\xspace}                 

 \def\PK      {\ensuremath{\mathrm{K}}\xspace}                 
 \def\Pb      {\ensuremath{\mathrm{b}}\xspace}                 
 \def\Pc      {\ensuremath{\mathrm{c}}\xspace}

 \def\Ps      {\ensuremath{\mathrm{s}}\xspace}

 \def\thebaroffset{0.0em}
}
{

 \def\Pmu         {\ensuremath{\mu}\xspace}                 
 \def\Pnu         {\ensuremath{\nu}\xspace}                 
                  
 \def\Ppi         {\ensuremath{\pi}\xspace}

 \def\Ptau        {\ensuremath{\tau}\xspace}

 \mathchardef\PDelta="7101
 \mathchardef\PXi="7104
 \mathchardef\PLambda="7103
 \mathchardef\PSigma="7106
 \mathchardef\POmega="710A
 \mathchardef\PUpsilon="7107
 \mathchardef\PPi="7105
 \def\PB      {\ensuremath{B}\xspace}                 
 \def\PD      {\ensuremath{D}\xspace}                 

 \def\PK      {\ensuremath{K}\xspace}                 
 \def\Pb      {\ensuremath{b}\xspace}                 
 \def\Pc      {\ensuremath{c}\xspace}

 \def\Ps      {\ensuremath{s}\xspace}

 \def\thebaroffset{0.18em}
}
\newcommand{\offsetoverline}[2][\thebaroffset]{\kern #1\overline{\kern -#1 #2}}%

\makeatletter
\ifcase \@ptsize \relax
  \newcommand{\miniscule}{\@setfontsize\miniscule{4}{5}}
\or
  \newcommand{\miniscule}{\@setfontsize\miniscule{5}{6}}
\or
  \newcommand{\miniscule}{\@setfontsize\miniscule{5}{6}}
\fi
\makeatother

\DeclareRobustCommand{\optbar}[1]{\shortstack{{\miniscule (\rule[.5ex]{1.25em}{.18mm})}
  \\ [-.7ex] $#1$}}

\def\mup        {{\ensuremath{\Pmu^+}}\xspace}
\def\mupm       {{\ensuremath{\Pmu^\pm}}\xspace}

\def\taup       {{\ensuremath{\Ptau^+}}\xspace}

\def\lepton     {{\ensuremath{\ell}}\xspace}

\def\ellp       {{\ensuremath{\ell^+}}\xspace}

\def\neu        {{\ensuremath{\Pnu}}\xspace}
\def\neub       {{\ensuremath{\overline{\Pnu}}}\xspace}
\def\neum       {{\ensuremath{\neu_\mu}}\xspace}

\def\neut       {{\ensuremath{\neu_\tau}}\xspace}
\def\neutb      {{\ensuremath{\neub_\tau}}\xspace}
\def\neul       {{\ensuremath{\neu_\ell}}\xspace}

\def\squark    {{\ensuremath{\Ps}}\xspace}

\def\cquark    {{\ensuremath{\Pc}}\xspace}
\def\cquarkbar {{\ensuremath{\overline \cquark}}\xspace}

\def\bquark    {{\ensuremath{\Pb}}\xspace}
\def\bquarkbar {{\ensuremath{\overline \bquark}}\xspace}

\def\pion   {{\ensuremath{\Ppi}}\xspace}

\def\pim    {{\ensuremath{\pion^-}}\xspace}

\def\kaon    {{\ensuremath{\PK}}\xspace}

\def\KorKbar {\kern \thebaroffset\optbar{\kern -\thebaroffset \PK}{}\xspace}

\def\Kp      {{\ensuremath{\kaon^+}}\xspace}

\def\Dbar    {{\ensuremath{\offsetoverline{\PD}}}\xspace}
\def\D       {{\ensuremath{\PD}}\xspace}

\def\DorDbar {\kern \thebaroffset\optbar{\kern -\thebaroffset \PD}\xspace}

\def\Dzb     {{\ensuremath{\Dbar{}^0}}\xspace}
\def\Dp      {{\ensuremath{\D^+}}\xspace}
\def\Dm      {{\ensuremath{\D^-}}\xspace}

\def\DpDm    {\ensuremath{\Dp {\kern -0.16em \Dm}}\xspace}

\def\Dstarm  {{\ensuremath{\D^{*-}}}\xspace}

\def\B       {{\ensuremath{\PB}}\xspace}

\def\BorBbar {\kern \thebaroffset\optbar{\kern -\thebaroffset \PB}\xspace}
\def\Bz      {{\ensuremath{\B^0}}\xspace}

\def\Bd      {{\ensuremath{\B^0}}\xspace}

\def\BdorBdbar {\kern \thebaroffset\optbar{\kern -\thebaroffset \Bd}\xspace}

\def\Bs      {{\ensuremath{\B^0_\squark}}\xspace}

\def\BsorBsbar {\kern \thebaroffset\optbar{\kern -\thebaroffset \Bs}\xspace}

\def\Y#1S{\ensuremath{\PUpsilon{(#1S)}}\xspace}

\def\LorLbar     {\kern \thebaroffset\optbar{\kern -\thebaroffset \PLambda}\xspace}

\newcommand{\decay}[2]{\ensuremath{\mathinner{#1\!\to #2}}\xspace}

\def\to                 {\ensuremath{\rightarrow}\xspace}

\def\qsq       {{\ensuremath{q^2}}\xspace}

\def\CP                {{\ensuremath{C\!P}}\xspace}

\def\Vcb  {{\ensuremath{V_{\cquark\bquark}^{\phantom{\ast}}}}\xspace}

\def\AT#1     {\ensuremath{A_{\mathrm{T}}^{#1}}\xspace}           

\def\C#1      {\ensuremath{\mathcal{C}_{#1}}\xspace}                       
\def\Cp#1     {\ensuremath{\mathcal{C}_{#1}^{'}}\xspace}                    
\def\Ceff#1   {\ensuremath{\mathcal{C}_{#1}^{\mathrm{(eff)}}}\xspace}        
\def\Cpeff#1  {\ensuremath{\mathcal{C}_{#1}^{'\mathrm{(eff)}}}\xspace}       
\def\Ope#1    {\ensuremath{\mathcal{O}_{#1}}\xspace}                       
\def\Opep#1   {\ensuremath{\mathcal{O}_{#1}^{'}}\xspace}                    

\newcommand{\aunit}[1]{\ensuremath{\text{\,#1}}}       

\newcommand{\tev}{\aunit{Te\kern -0.1em V}\xspace}
\newcommand{\gev}{\aunit{Ge\kern -0.1em V}\xspace}
\newcommand{\mev}{\aunit{Me\kern -0.1em V}\xspace}
\newcommand{\kev}{\aunit{ke\kern -0.1em V}\xspace}
\newcommand{\ev}{\aunit{e\kern -0.1em V}\xspace}
 
\newcommand{\mevc}{\ensuremath{\aunit{Me\kern -0.1em V\!/}c}\xspace}
\newcommand{\gevc}{\ensuremath{\aunit{Ge\kern -0.1em V\!/}c}\xspace}
\newcommand{\mevcc}{\ensuremath{\aunit{Me\kern -0.1em V\!/}c^2}\xspace}
\newcommand{\gevcc}{\ensuremath{\aunit{Ge\kern -0.1em V\!/}c^2}\xspace}

\def\fb   {\ensuremath{\aunit{fb}}\xspace}
\def\invfb   {\ensuremath{\fb^{-1}}\xspace}

\def\gsim{{~\raise.15em\hbox{$>$}\kern-.85em
          \lower.35em\hbox{$\sim$}~}\xspace}
\def\lsim{{~\raise.15em\hbox{$<$}\kern-.85em
          \lower.35em\hbox{$\sim$}~}\xspace}

\newcommand{\Real}{\ensuremath{\mathcal{R}e}\xspace}
\newcommand{\Imag}{\ensuremath{\mathcal{I}m}\xspace}

\def\pt         {\ensuremath{p_{\mathrm{T}}}\xspace}

\def\tell1  {TELL1\xspace}
\def\ukl1   {UKL1\xspace}

\newcommand{\lhcborcid}[1]{\href{https://orcid.org/#1}{\hspace*{0.1em}\raisebox{-0.45ex}{\includegraphics[width=1em]{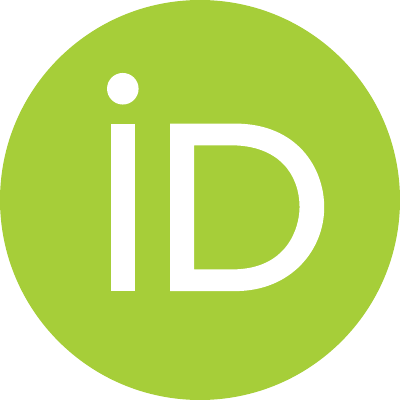}}}}

\hypersetup{
  colorlinks   = true, 
  urlcolor     = blue, 
  linkcolor    = blue, 
  citecolor    = red   
}

\ifEnableSectionTOCLinks
    \usepackage[explicit]{titlesec} 
    
    \let\oldcontentsline\contentsline
    \renewcommand

    \titleformat{\section}{\normalfont\Large\bf}{\hyperlink{tocsection.\thesection}{{\thesection} \parbox[t]{\dimexpr\textwidth-1pc}{#1}}}{1pc}{}

    \titleformat{\subsection}{\normalfont\bf}{\hyperlink{tocsubsection.\thesubsection}{{\thesubsection} \parbox[t]{\dimexpr\textwidth-1pc}{#1}}}{1pc}{}

    \titleformat{name=\section,numberless}[display]{}{}{0pt}{\normalfont\Huge\bfseries #1}
\fi

\usepackage{cite} 
\usepackage{LHCb/mciteplus}

\usepackage{longtable} 
\usepackage{comment}

\def\msqmiss {\ensuremath{m_{\rm miss}^2 \,}}
\def\BztoDstMuNu {{\ensuremath{\decay{\Bz}{\Dstarm \mup\neum}}}\xspace}
\def\BztoDstLNu {{\ensuremath{\decay{\Bz}{\Dstarm \ell^+\neum}}}\xspace}
\def\BztoDstTauNu {{\ensuremath{\decay{\Bz}{\Dstarm \tau^+\nu_\tau}}}\xspace}
\def\BtoDststMuNu {{\ensuremath{\decay{B}{D^{\ast\ast}\mu\neum}}}\xspace}
\def\BtoDststTauNu {{\ensuremath{\decay{\B}{D^{\ast\ast}\tau\neut}}}\xspace}
\def\BstoDsstMuNu {{\ensuremath{\decay{\Bs}{D_s^{\ast\ast}\mu\neum}}}\xspace}
\def\BtoDstHcX {{\ensuremath{\decay{B}{\Dstarm H_{c}[X']}}}\xspace}

\newcommand{\phm}{\phantom{\ensuremath{-}}}

\begin{document}

\renewcommand{\thefootnote}{\fnsymbol{footnote}}
\setcounter{footnote}{1}


\begin{titlepage}
\pagenumbering{roman}

\vspace*{-1.5cm}
\centerline{\large EUROPEAN ORGANIZATION FOR NUCLEAR RESEARCH (CERN)}
\vspace*{1.5cm}
\noindent
\begin{tabular*}{\linewidth}{lc@{\extracolsep{\fill}}r@{\extracolsep{0pt}}}
\ifthenelse{\boolean{pdflatex}}
{\vspace*{-1.5cm}\mbox{\!\!\!\includegraphics[width=.14\textwidth]{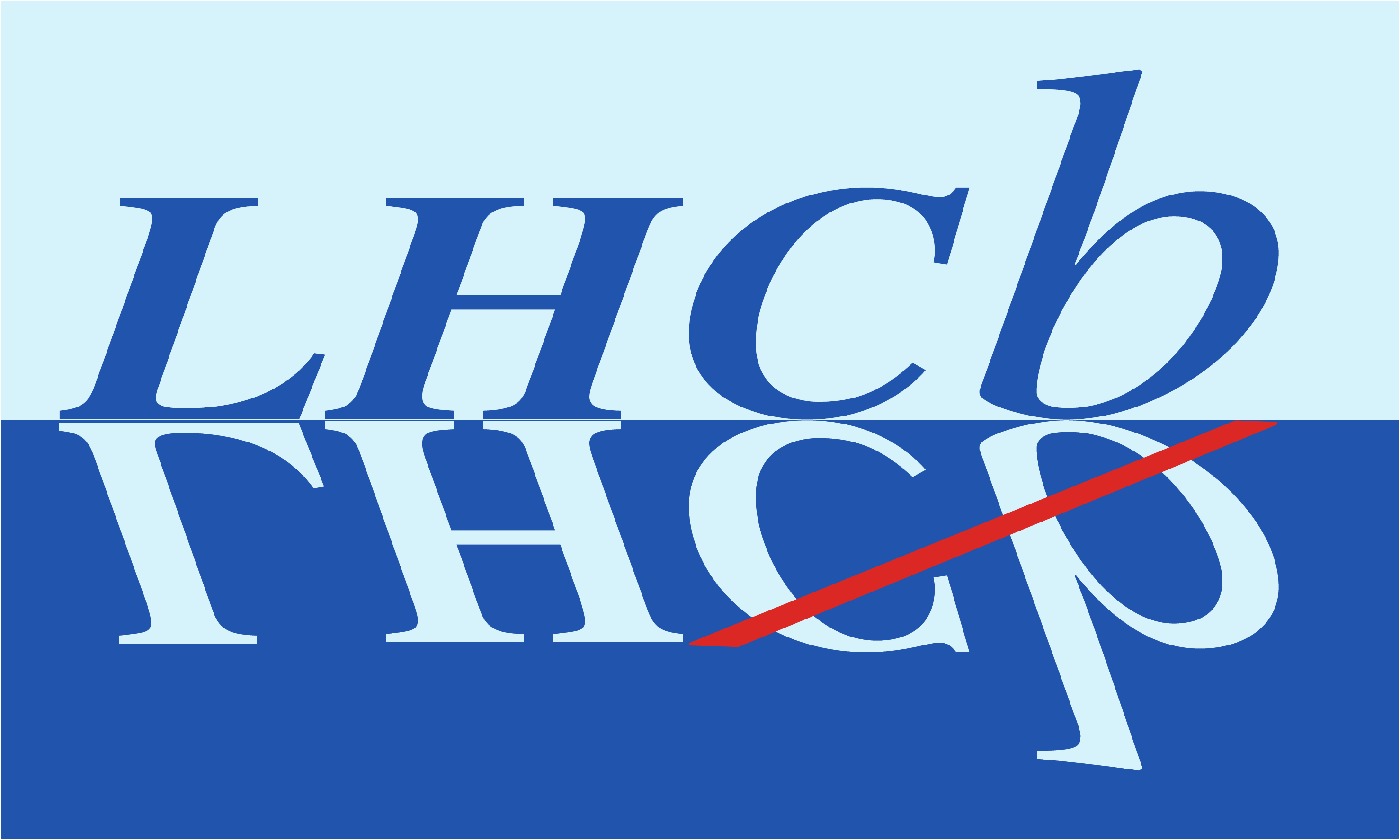}} & &}%
{\vspace*{-1.2cm}\mbox{\!\!\!\includegraphics[width=.12\textwidth]{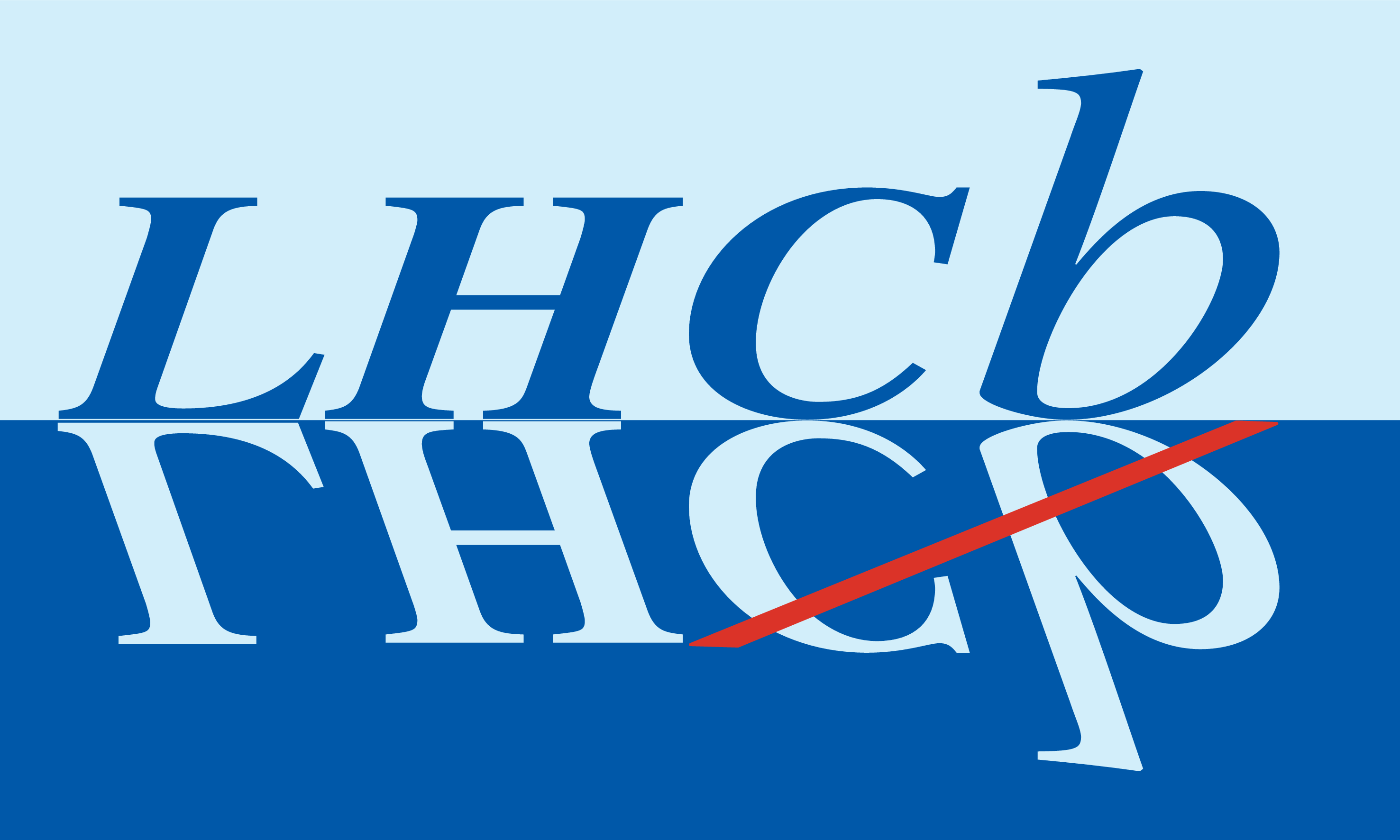}} & &}%
\\
 & & CERN-EP-2026-306 \\  
 & & LHCb-PAPER-2026-038 \\  
 & & \today \\ 
 & & \\
\end{tabular*}

\vspace*{3.5cm}

{\normalfont\bfseries\boldmath\huge
\begin{center}
  \papertitle 
\end{center}
}

\vspace*{2.0cm}

\begin{center}
\paperauthors\footnote{Authors are listed at the end of this Letter.}
\end{center}

\vspace{\fill}

\begin{abstract}
  \noindent
The first measurement of Wilson coefficients associated with New Physics operators using an angular analysis of $B^{0}\to D^{\ast-}\mu^{+}\nu_{\mu}$ decays is presented. The data sample used corresponds to an integrated luminosity of 3 $\mathrm{fb}^{-1}$ collected by the LHCb experiment in proton-proton collisions at centre-of-mass energies of 7 and 8 $\mathrm{TeV}$. The Wilson coefficients are incorporated directly in the fit to data allowing experimental effects to be accounted for consistently. The search for New Physics contributions is performed assuming different scenarios for the structure of potential new interactions. The New Physics Wilson coefficients determined are consistent with zero, in agreement with the Standard Model. Hadronic form-factor parameters,  measured using the same strategy and assuming the Standard Model, are  compatible with existing determinations.  
  
\end{abstract}

\vspace*{2.0cm}

\begin{center}
  Submitted to
  Phys.~Rev.~Lett. 
\end{center}

\vspace{\fill}

{\footnotesize 
\centerline{\copyright~\papercopyright. \href{\paperlicenceurl}{\paperlicence}.}}
\vspace*{2mm}

\end{titlepage}


\newpage
\setcounter{page}{2}
\mbox{~}
%
%
%
%


\renewcommand{\thefootnote}{\arabic{footnote}}
\setcounter{footnote}{0}


\cleardoublepage


\pagestyle{plain} 
\setcounter{page}{1}
\pagenumbering{arabic}



In the Standard Model (SM), the \decay{\bquarkbar}{\cquarkbar\ellp\neul} transition, where \lepton denotes any lepton flavour, proceeds via a tree-level $W$ boson exchange.\footnote{The inclusion of charge conjugate processes is implicit  throughout  this Letter.} Recent lepton flavour universality tests comparing the rate of such transitions for tau leptons with those for electrons or muons have led to a tension of 3.4~standard deviations with the SM predictions~\cite{HFLAV:2024ctg}. These results are complemented by measurements of the \BztoDstLNu angular distribution by the Belle~\cite{Belle:2010qug, Belle:2018ezy,Belle:2023bwv}, Belle~II~\cite{Belle-II:2023okj,Belle:2023xgj} and BaBar~\cite{BaBar:2007cke,BaBar:2019vpl} collaborations, which determined the magnitude of the CKM matrix element governing the $b \to c$ quark transition, $|\Vcb|$, the hadronic form-factor parameters and angular coefficients of the decay. The interpretation of these measurements in terms of SM and New Physics (NP) operators has been addressed in subsequent theoretical  studies~\cite{Bordone:2026gqs,Bobeth:2021lya,Jung:2018lfu}. 

This Letter introduces a novel approach for the first direct measurement of Wilson coefficients (WCs) associated with New Physics operators in \BztoDstMuNu signal decays via a five-dimensional fit to three decay angles, \qsq $=(P_{B^{0}}-P_{\Dstarm})^2$ and the missing mass squared $\msqmiss = (P_{B^{0}}-P_{\Dstarm}-P_{\mup})^2$, where $P_X$ represents the four-momentum of particle $X$. The $\Dstarm\mup$ final state is reconstructed via the \decay{\Dstarm}{\Dzb\pim} and \decay{\Dzb}{\Kp\pim} decays. The decay angles are defined as follows: $\theta_\mu$ ($\theta_d$) is the angle between the \mup (\Dzb) momentum and the direction opposite to the \Bz momentum in the rest frame of the virtual $W$ boson (\Dstarm meson), and $\chi$ is the angle between the $W$ and \Dstarm decay planes. Generic NP contributions are incorporated directly into the signal model used in the data analysis. This allows the experimental effects to be varied consistently with the NP contributions and form-factor parameters.

The data used correspond to an integrated luminosity of 3\invfb collected by the LHCb experiment in proton-proton collisions at centre-of-mass energies of 7 and 8\tev. Various scenarios for the NP contributions are presented using the Bernlochner--Ligeti--Papucci--Robinson (BLPR)~\cite{Bernlochner:2017jka} formalism for the hadronic form factors. In addition, under SM assumption, the first LHCb measurement of the Boyd--Grinstein--Lebed (BGL)~\cite{Boyd:1997kz} hadronic form-factor parameters in \BztoDstMuNu decays is presented. Additional SM fits using Caprini--Lellouch--Neubert (CLN)~\cite{Caprini_1998} and BLPR parameterisations from this analysis are presented in Ref.~\cite{LHCb-PAPER-2026-046}.

The \lhcb detector, described in detail in Refs.~\cite{LHCb-DP-2008-001,LHCb-DP-2014-002}, is a single-arm forward
spectrometer covering the \mbox{pseudorapidity} range $2<\eta <5$,
designed for studying particles containing \bquark or \cquark
quarks. The online event selection is performed by a hardware trigger~\cite{LHCb-DP-2012-004} based on calorimeter and muon information, followed by a software stage which applies full software event reconstruction.
Simulated events produced by software packages described in Refs.~\cite{Sjostrand:2006za,*Sjostrand:2007gs,Lange:2001uf,Golonka:2005pn,Allison:2006ve, *Agostinelli:2002hh} are used to optimise the signal selection and to model the signal and backgrounds. To ensure simulation describes data well, corrections first introduced in Ref.~\cite{LHCb-PAPER-2022-039}, which uses the same trigger selection and data as this analysis, are applied.

At the hardware stage, events must be triggered by activity unrelated to the signal candidate or by high transverse energy signals in the calorimeter due to the $\Dzb$ decay products. In the software stage, \decay{\Dzb}{\Kp\pim} candidates with transverse momentum (\pt) above 2\gevc are retained. The \Dzb decay products are each required to have momenta greater than 5\gevc and at least one track must have \pt greater than 1.5\gevc. The \Dzb momentum vector must point back to a primary vertex (PV) in the event.

Offline selection criteria ensure that the \Kp and \pim candidates are consistent with their assigned particle identification hypotheses, that the \Dzb candidate has an invariant mass within 23.5\mevcc of its known value~\cite{PDG2024} and its decay vertex is significantly displaced from any PV. The \Dstarm candidate is formed by combining a \Dzb candidate with a pion, satisfying requirements on the kinematic and vertex-fit quality of the decay chain. The mass difference between the \Dstarm  and \Dzb candidates 
 has to be between 144\mevcc and 147\mevcc. 
The muon candidates must be consistent with the muon particle identification hypothesis, separated significantly from any PV and form a good vertex with the \Dstarm candidate. It must have momentum in the range 6--100\gevc and $\pt> 1.2\gevc$ 
to limit the contamination from background decays with low-momentum muons, including \BztoDstTauNu with \decay{\taup}{\mup\neum \neutb} decays.
The \Dstarm\mup combinations must have an invariant mass between 2500\mevcc and 5200\mevcc and their momentum vector must point back to the PV most compatible with the flight direction of the \Bz candidate.
Partially reconstructed backgrounds containing tracks originating from the  $B$-decay vertex are suppressed using a boosted decision tree~\cite{Breiman,AdaBoost} as in Ref.~\cite{LHCb-PAPER-2015-025}. 

Despite the presence of an undetected neutrino in the final state the \Bz momentum can be estimated by imposing momentum conservation of the visible system with respect to the vector defined between the \Bz production and decay vertices, and assuming the known \Bz mass~\cite{PDG2024}. This results in a quadratic equation with a two-fold ambiguity in the \Bz momentum. One of the two solutions, selected randomly to resolve the ambiguity, is used to calculate the decay angles and \qsq, which have resolutions between 8 and 12\%~\cite{LHCb-PAPER-2026-046}. The \msqmiss, calculated using the rest-frame approximation from Ref.~\cite{LHCb-PAPER-2015-025}, is used to separate signal from background components.

A five-dimensional binned-likelihood fit to the three decay angles, \qsq and \msqmiss is employed to characterise the differential decay rate of the signal, exploiting kinematic differences to  separate it from background modes. Five-dimensional histogram templates are constructed using five intervals for each of the three angles, four intervals in \qsq and three intervals in \msqmiss. 

Each contribution to the fit model consists of a template histogram derived either from simulation or specifically selected data samples. The hadronic form-factor parameters and the WCs in the signal model are varied using the HAMMER tool~\cite{Bernlochner:2020tfi,hammer_zenodo} and the fitting interface from Ref.~\cite{GarciaPardinas:2020yrd}. In this fit procedure, event weights are associated with each variation of the parameters that are computed using the truth-level phase-space coordinates. In this way the fitting templates receive consistent modifications for the detector effects that alter the true variables in simulation. The most abundant background originates from \BtoDststMuNu  decays, including the lowest-lying excited $D^{\ast\ast}$ states: $D_{1}(2420)$, $D^{\ast}_{2}(2460)$ and $D'_{1}(2430)$. These decays are less well understood than those involving the lower mass states, despite recent measurements by \belle~\cite{Belle:2022yzd} and \lhcb~\cite{LHCb-PAPER-2024-037} collaborations. The Bernlochner--Ligeti--Robinson (BLR) form-factor model~\cite{Bernlochner:2016bci} is used to vary the form-factor parameters for these background decays, with Gaussian priors obtained from a fit to an independent control sample measured in Ref.~\cite{LHCb-PAPER-2022-039}. A single component with overall yield determined by the fit accounts for \BtoDststTauNu  decays, where $D^{\ast\ast}$ represents the $D_1(2420), D_2^{\ast}(2460)$ and $D_1'(2430)$ excited states. The background component from \BstoDsstMuNu decays, with $D_s^{\ast\ast}$ indicating the overall contribution from the $D_{s1}(2536)$ and $D_{s2}^{\ast}(2573)$ excited states, is also modelled using BLR whose form-factor parameters are shared with the \BtoDststMuNu modes. 
The background from \BztoDstTauNu decays is modelled with the same form-factor parameterisation as the signal \BztoDstMuNu decay, explained later in the text, having its overall yield as a fit parameter.
Additional background components arise from decays to heavier charmed hadrons decaying as \decay{D^{\ast\ast}}{\Dstarm\pi\pi} and \BtoDstHcX with \decay{H_{c}}{\mup X}, where $H_c$ indicates a charmed hadron, and $X, X'$ additional particles. Their corresponding simulation templates are weighted with a shape variation determined using control data samples in Ref.~\cite{LHCb-PAPER-2022-039}. The uncertainties of the shape variations are treated as a systematic uncertainty. Background can also arise when a hadron track is misidentified as the muon candidate (MisID). To model this, the approach developed in Ref.~\cite{LHCb-PAPER-2022-039} is employed, using a data sample selected identically to the signal except for the track paired with the \Dstarm not satisfying the muon-identification criteria. Combinatorial background arises from unrelated \Dstarm and muon candidates or unrelated \Dzb and \pim mesons. It is estimated using a data sample where the \Dstarm is combined with a muon candidate of the same charge (same-sign sample), and a sample of \Dzb candidates paired with a low-momentum pion of the wrong charge. Differences between the same-sign sample and the combinatorial background are quantified by comparing the signal and same-sign samples with a control region with reconstructed $\Dstarm \mupm$ invariant masses above 5280\mevcc, where random combinations dominate. Based on this comparison, a correction to the same-sign sample is derived.

\begin{figure}[tb] 
  \begin{center}
    \includegraphics[width=0.49\textwidth]{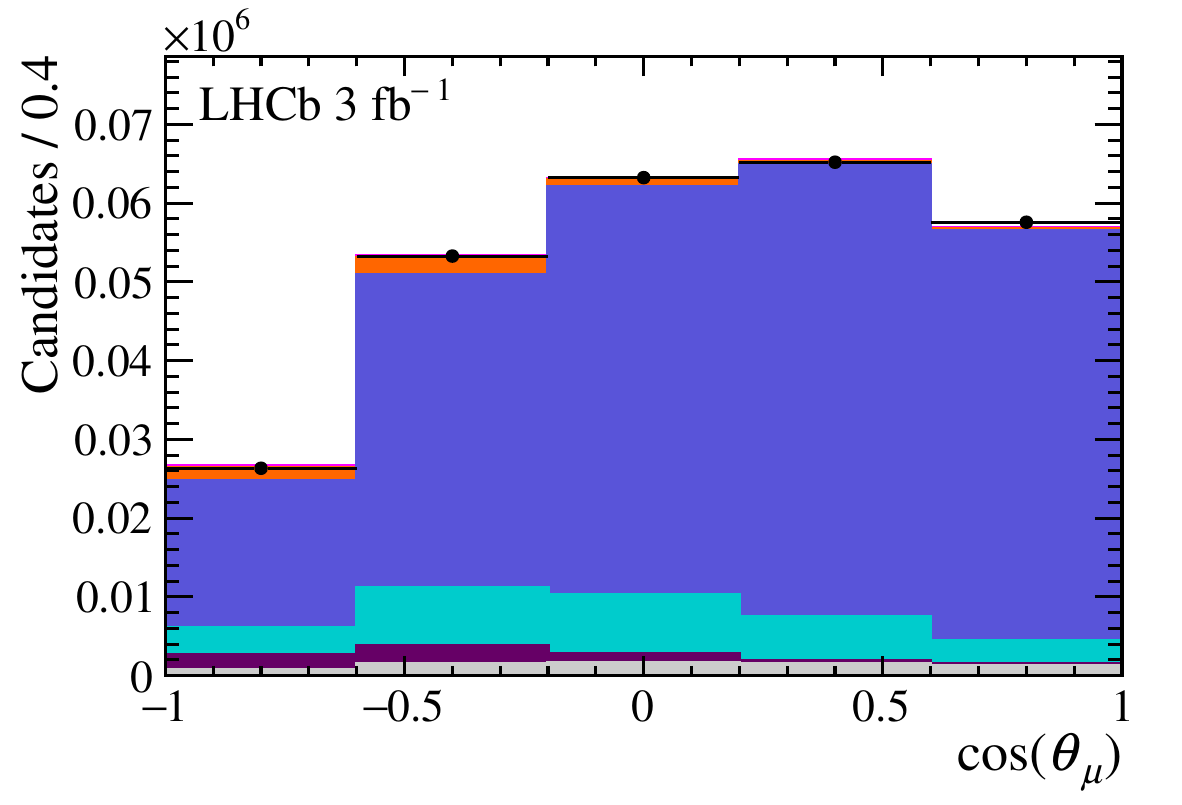}
    \includegraphics[width=0.49\textwidth]{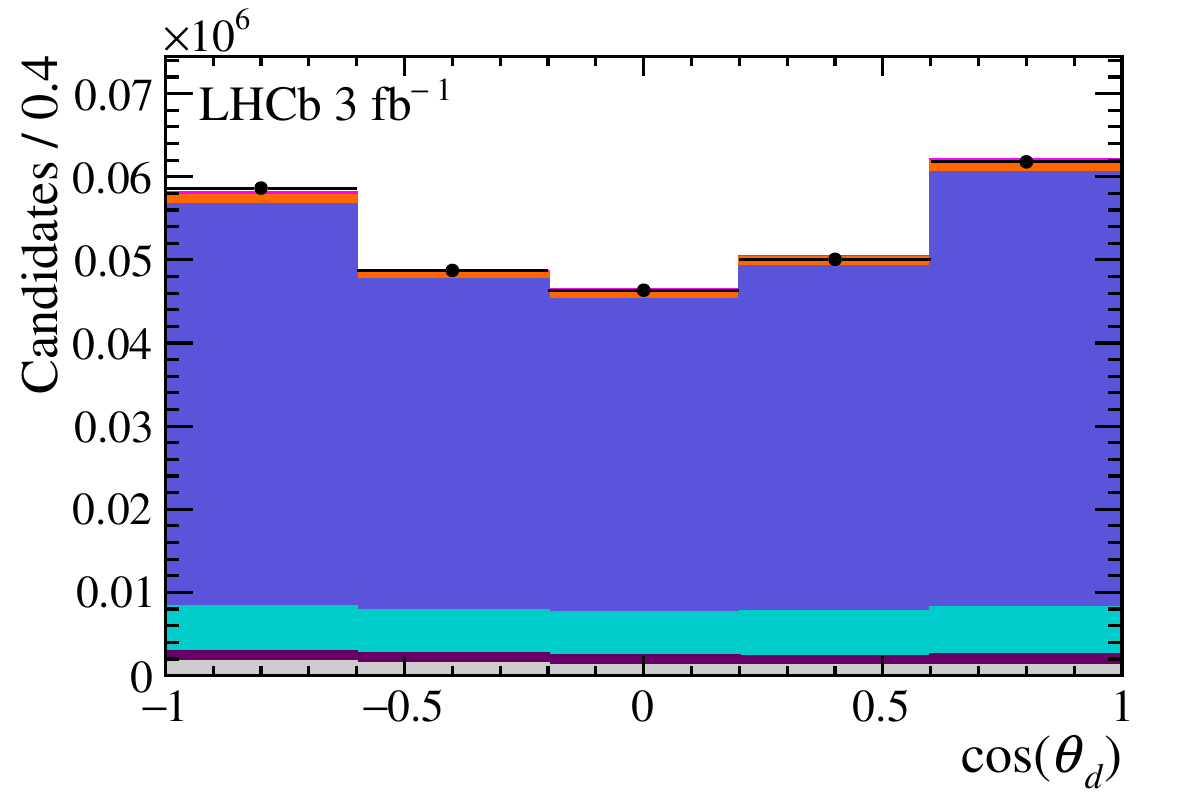}\\
    \includegraphics[width=0.49\textwidth]{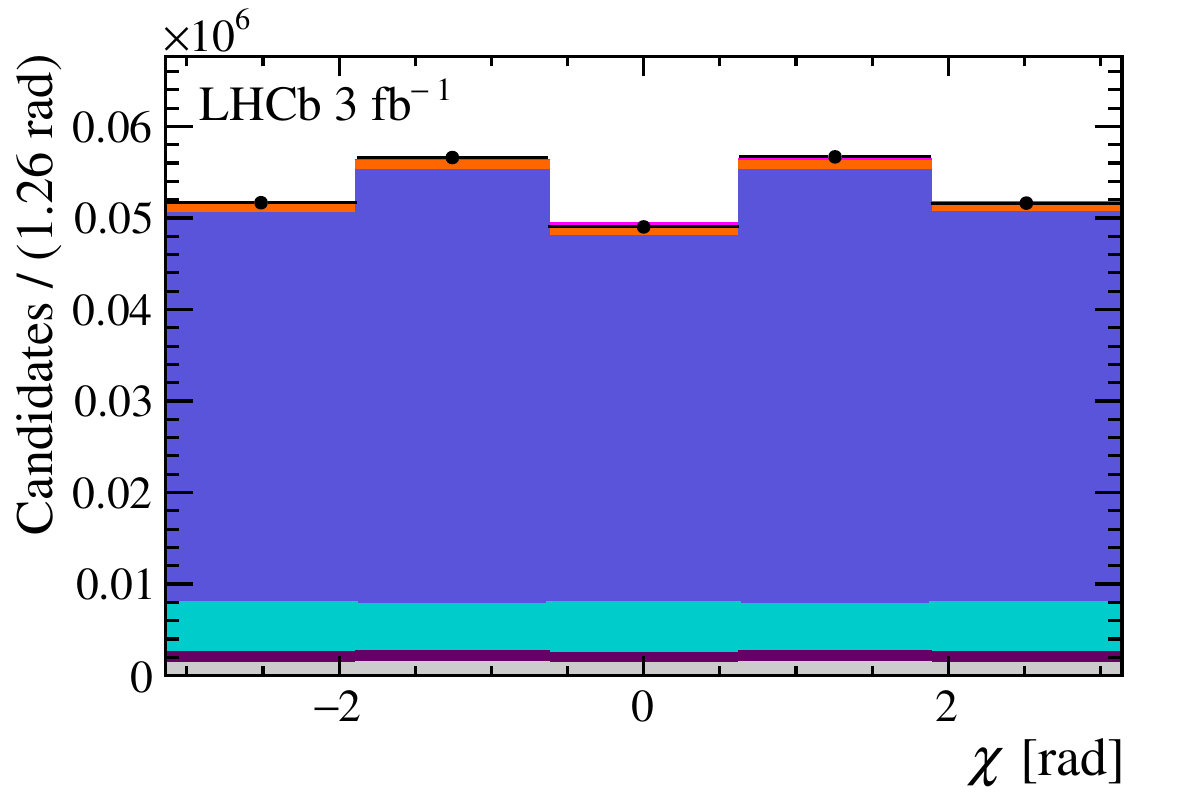}  
    \includegraphics[width=0.49\textwidth] {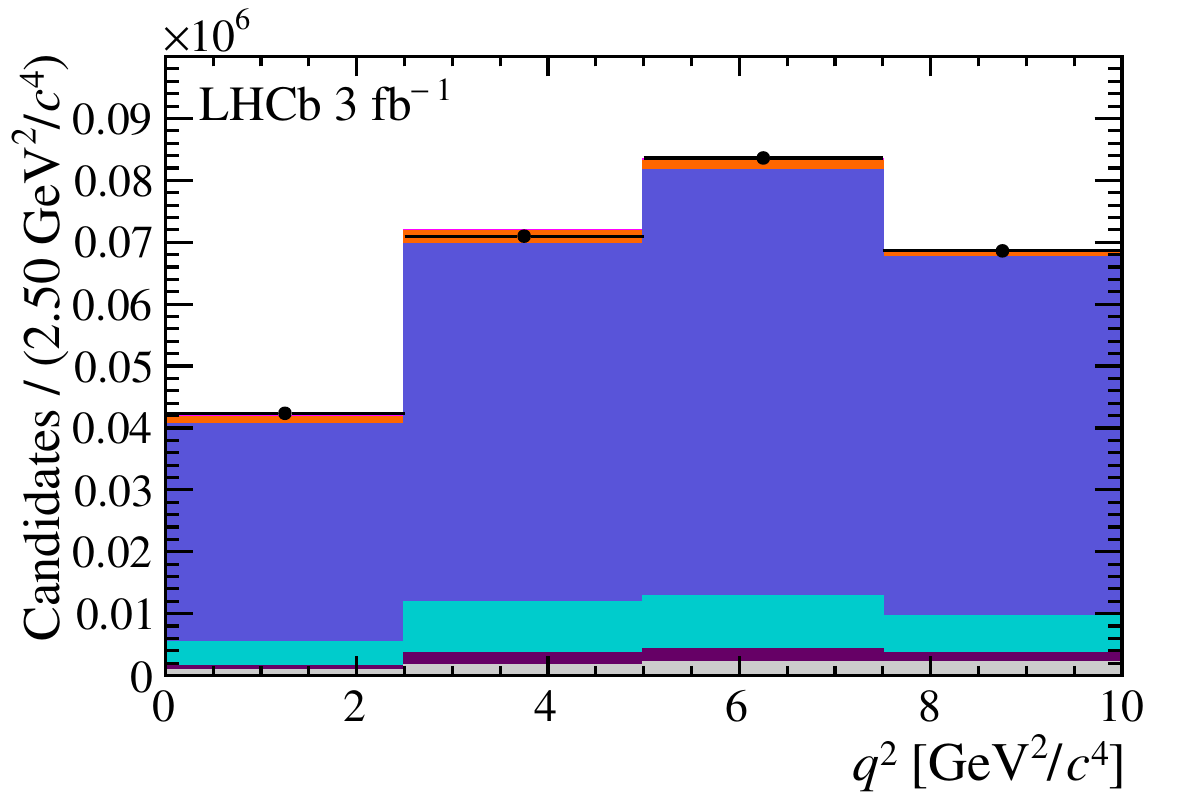}\\   
    \includegraphics[width=0.49\textwidth]  {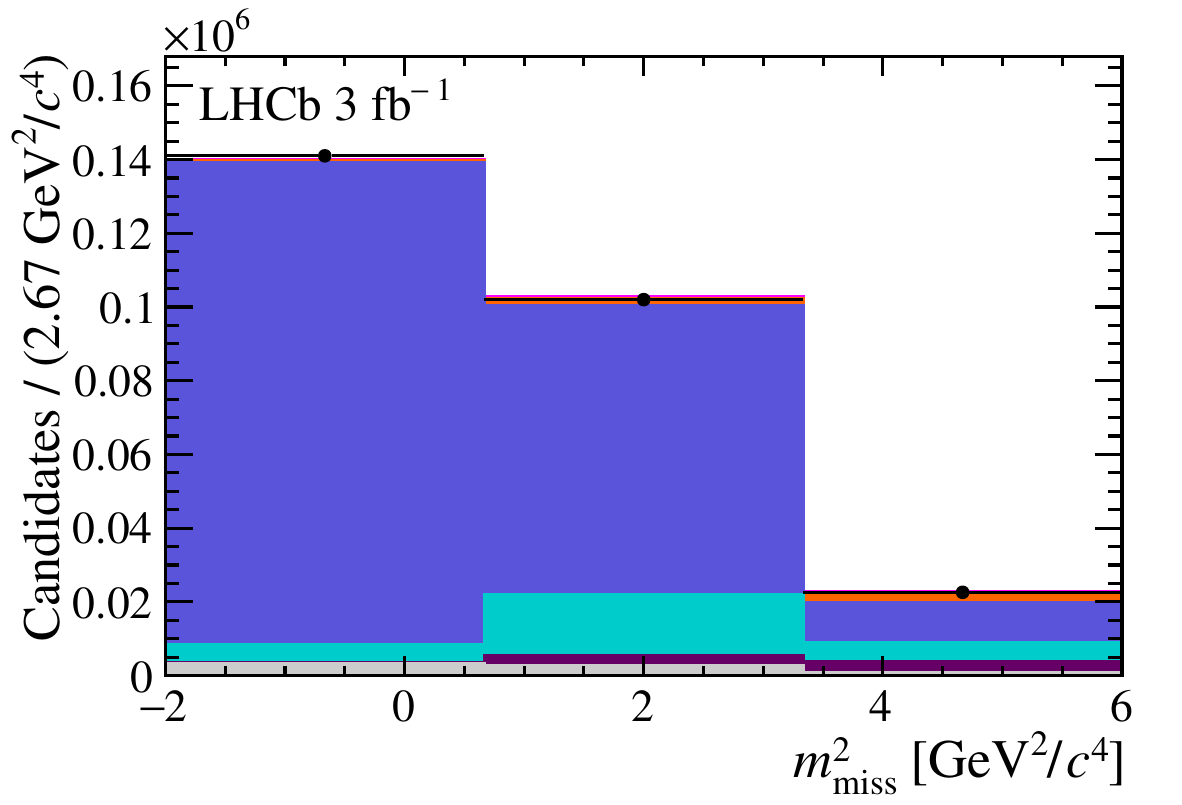} 
    \includegraphics[width=0.49\textwidth]{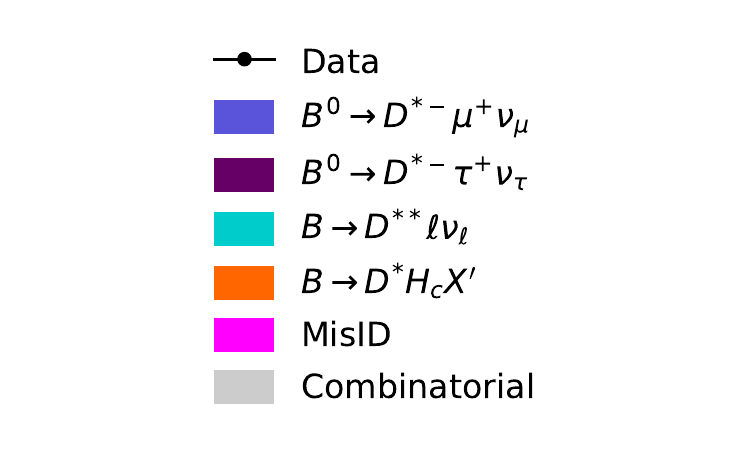}
  \end{center} 
  \caption{Distributions of the decay angles, \qsq and \msqmiss with the projection of the BGL fit model result, measured under SM assumption, also shown.}
  \label{fig:Fit}
\end{figure}
 
Fits to data are performed with various  assumptions for the signal decays. 
In the SM fit, the BGL formalism is used to describe the hadronic form factors as a series expansion in the conformal variable (labelled as $z$ in Refs.~\cite{Boyd:1997kz,LHCb-PAPER-2026-046}), obtained from a conformal mapping of $q^2$. The expansion is characterised by the $a_i, b_i, c_i$ and $d_i$ coefficients using the notation from Ref.~\cite{Bernlochner:2019ldg,LHCb-PAPER-2026-046}. The Bayesian information criterion (BIC) method~\cite{Schwarz:1978tpv} is used to choose the order for each of the parameters of the BGL coefficient series resulting in fits for $a_0$, $a_1$, $b_1$, $c_1$, $c_2$. The value of $b_0$ is set to that of the BGL$_{222}$ fit from  Ref.~\cite{Bernlochner:2019ldg} because this analysis is not sensitive to the overall normalisation required for its determination. The helicity-suppressed parameters $d_0$ and $d_1$ are fixed to the predictions from Ref.~\cite{Bigi:2017jbd}. The fit projections from the BGL fit are shown in Fig.~\ref{fig:Fit}.

Five NP scenarios are considered and NP WCs are determined simultaneously with the form-factor parameters. The BLPR formalism is used, with all form-factor parameters floating except for $\chi_{3}'(1)$ and $\chi_{2}(1)$ (notation in Ref.~\cite{Bernlochner:2017jka,LHCb-PAPER-2026-046}) 
for which fixed values are taken from Ref.~\cite{Bernlochner:2017jka} and the SM BLPR fit in Ref~\cite{LHCb-PAPER-2026-046}. The NP scenarios probe scalar ($S_{LL}$), vector ($V_{RL}$), and tensor ($T_{LL}$) interactions, motivated by charged-Higgs, vector-like doublet, and broader NP models, including leptoquarks in which multiple WCs may vary simultaneously \cite{Jung:2018lfu}. The indices denote the $b$-quark and neutrino chiralities. The first three scenarios assume a NP structure that modifies one WC at a time: $S_{LL}$, $V_{RL}$ or $T_{LL}$. The remaining two considered scenarios have less stringent assumptions on the NP structure. Given that only marginal sensitivity to the imaginary parts of the WCs is expected in this \CP-averaged analysis, a fit configuration assuming all WCs are real is also presented. The other configuration considers combinations of the WCs, following Ref.~\cite{Bobeth:2021lya}. In particular, the pseudoscalar WC is defined as $C_P = S_{RL} - S_{LL}$; only this combination affects \BztoDstMuNu, since $S_{RL} + S_{LL}$ does not contribute. As an overall phase between the WCs is unobservable, one of them can be fixed real and positive, with the tensor WC arbitrarily chosen. The fit parameters for this most general NP configuration include: $\Real(C_P)$, $\Imag(C_P)$, $\Real(V_{RL})$, $\Imag(V_{RL})$, $\Real(T_{LL})$.

The fitting procedure has been inspected for stability, potential biases and uncertainty coverage using a set of pseudoexperiments for each NP and form factor configuration. Pseudoexperiments are generated from the total fit model, with Poisson fluctuations applied to the number of events of each component. The form-factor fit is unbiased and yields well-estimated uncertainties. In the single WC scenario, the pseudoexperiments show unbiased results with correct coverage for $V_{RL}$ but not for $S_{LL}$ or $T_{LL}$. Hence, a two-dimensional Feldman--Cousins~\cite{Feldman:1998vq} scan is performed to obtain the correct uncertainty coverage for the real and imaginary part of the WC parameters. In the multiple WC fit configurations, the pseudoexperiments show a Gaussian shape of the one-dimensional projection of the likelihood with a small bias in the central values and underestimation of the MINOS~\cite{James:1975dr} uncertainties, which are therefore scaled to include  68\% of the pseudoexperiments. The biases are corrected by estimating the mode of the multidimensional residual distribution using kernel density estimation (KDE). A systematic uncertainty is assigned to this estimate as the difference between the mean of the residual distribution and the KDE mode.

Other systematic uncertainties include finite sizes of the simulated samples used to construct the fit templates, residual differences between simulation and data, choice of fixed form-factor parameters, modelling of background components and Coulomb correction~\cite{deBoer:2018ipi}. In the SM BGL form-factor fit a systematic uncertainty is also associated with the truncation of the BGL form-factor parameters series, while the measurement of the NP WCs is also affected by the NP contributions assumed in \decay{\Bz}{ \Dstarm \taup \neut} decays, and bias correction, where relevant. Table~\ref{tab:systematics} summarises the dominant systematic uncertainties in each fit configuration. 

\begin{table}
\setlength{\tabcolsep}{3pt}
\centering
\caption{Systematic uncertainties on the BGL form-factor parameters and NP WCs. The total systematic uncertainties are obtained assuming no correlations among the contributions.}
\label{tab:systematics}

\begin{tabular}{ccccc|c}
Systematic & Simulation & NP in  & Fit & Bias & Total\\  
source & size & $D^{\ast}\tau\neut$ & models & corr. & syst.\\
\hline
\multicolumn{6}{@{} c}{SM BGL fit}\\
\hline
$a_0$ & $<$0.001\phantom{$<$} & - & 0.002 & - & 0.002\\   
$a_1$ & 0.019 & - & 0.020 & - & 0.028 \\ 
$b_1$ & 0.004 & - & 0.031 & - & 0.031 \\ 
$c_1$ & 0.001 & - & 0.005 & - & 0.005 \\ 
$c_2$ & 0.022 & - & 0.014 & - & 0.027 \\ 
\hline			
\multicolumn{6}{@{} c}{Single WC fits}\\
\hline
$\Real(S_{LL})$ & 0.081 & 0.071 & 0.059 & - & 0.123 \\  
$\Imag(S_{LL})$ & 0.027 & 0.018 & 0.084 & - & 0.091\\[0.7ex] 
\hline

$\Real(V_{RL})$ & 0.006 & 0.004 & 0.006 & - & 0.010 \\  
$\Imag(V_{RL})$ & 0.010 & 0.001 & 0.007 & -& 0.012\\[0.7ex] 
\hline

$\Real(T_{LL})$ & 0.004 & 0.004 & 0.004 & -& 0.007 \\ 
$\Imag(T_{LL})$ & 0.001 & $<$0.001\phantom{$<$} & 0.001 & -& 0.001 \\ [1.0ex] 
\hline
\multicolumn{6}{@{} c}{Multiple $\Real$ WC fits}\\ 
\hline
$\Real(S_{LL})$ & 0.089 & 0.013 & 0.052 & 0.142 & 0.176\\   
$\Real(V_{RL})$ & 0.006 & 0.004 & 0.005 &$<$0.001\phantom{$<$} & 0.009\\  
$\Real(T_{LL})$ & 0.004 & 0.004 & 0.004 & 0.002 & 0.007 \\ [1.0ex]  
\hline
\multicolumn{6}{@{} c}{Multiple WC fits}\\
\hline
$\Real(C_P)$ & 0.081 & 0.022& 0.044 & 0.109 & 0.144 \\  
$\Imag(C_P)$ & 0.074 & 0.023& 0.074 & 0.069 & 0.127 \\ [0.7ex] 
$\Real(V_{RL})$ & 0.006 & 0.005& 0.006 & 0.001 & 0.010\\  
$\Imag(V_{RL})$ & 0.010 & 0.001& 0.008 & 0.002 & 0.013\\ [0.7ex] 
$\Real(T_{LL})$ & 0.004& 0.004& 0.009 & 0.002 & 0.011 \\  
[1.0ex]
\hline
\end{tabular}
\end{table}

The systematic uncertainty due to the simulation samples size is estimated using bootstrap resampling~\cite{efron:1979}. 
To estimate the impact of neglecting NP in \BztoDstTauNu decays, each fit is repeated 1000 times with the \BztoDstTauNu WC fixed to a different value. The values are randomly selected from a range compatible with published measurements of branching-fraction ratios~\cite{LHCb-PAPER-2022-039,HFLAV23}. For both cases above, the systematic uncertainty is the standard deviation of the distribution of fit results.

Systematic uncertainties affecting the fit model are assessed by comparing alternative and nominal fit results. The impact of residual differences between data and simulation is evaluated by varying the alternative fit templates, either by an additional correction, or using an alternative choice of variables in the simulation corrections.
The impact of fixing form-factor parameters, namely $b_{0}$ and $d_{i}$ in the BGL formalism and $\chi_{3}'$ and $\chi_{2}(1)$ in the BLPR one, is assessed with alternative fits sampling different values for these parameters, within the uncertainties reported in Ref.~\cite{Bernlochner:2019ldg},~\cite{Bigi:2017jbd}, and~\cite{Bernlochner:2017jka} respectively. The uncertainty due to the BGL truncation is estimated using an alternative fit with one additional higher-order term in the $a$, $b$ and $c$ expansion series. The impact of imperfect hadron misID modelling is evaluated by comparing fits with alternative models for this component. The uncertainty on the shape variation of the higher excited \BtoDststMuNu and \BtoDstHcX templates is estimated by performing fits using alternative shapes compatible with those measured in Ref.~\cite{LHCb-PAPER-2022-039}.
The impact of neglecting the Coulomb interaction corrections in simulated events is assessed by weighting candidates in the \BztoDstMuNu signal template using Eq.~16 in Ref.~\cite{deBoer:2018ipi}.

The measured values of the NP WC parameters for the five scenarios considered are given in Table~\ref{tab:results} and are consistent with the SM. The results reported in this Letter are also compatible with those of Ref.~\cite{Bordone:2026gqs} and have better precision for the vector and tensor WCs. This is the first direct experimental measurement of NP WCs in \BztoDstMuNu decays disentangling them from the associated hadronic form-factor parameters in the decay and employing a novel approach with results that complement the theory fits.

\begin{figure}[h]  
  \begin{center}
    \includegraphics[width=0.48\textwidth]{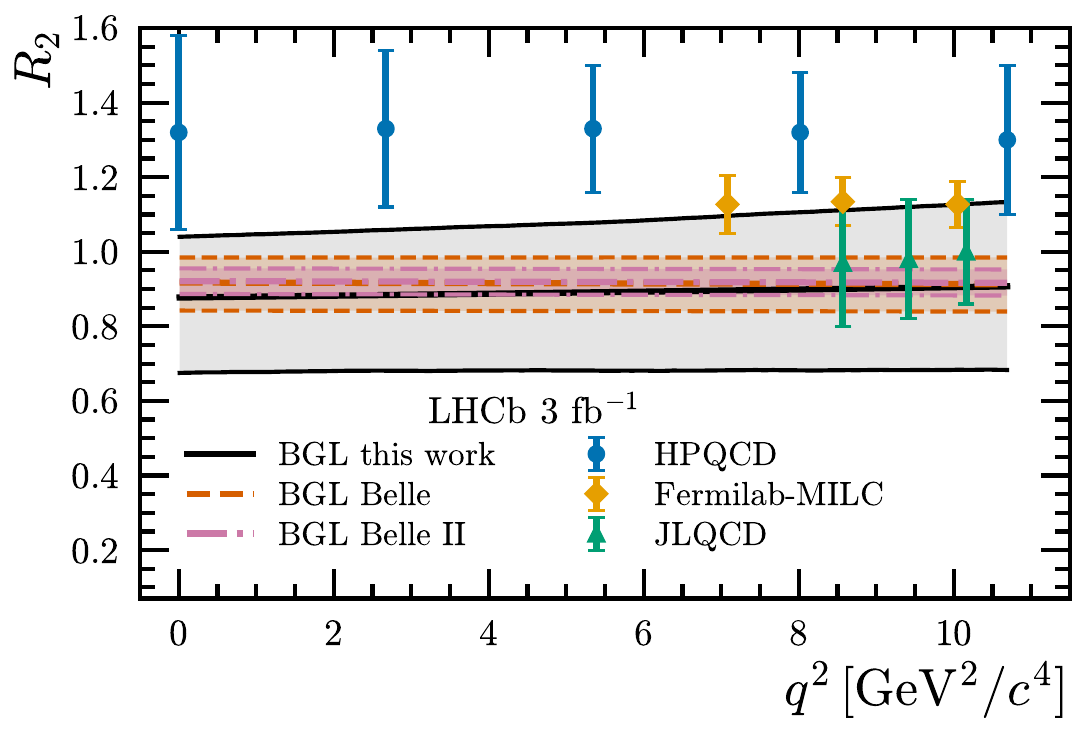}
  \end{center} 
  \caption{Ratio of hadronic form-factors $R_2$ (see Eq.~11 in Ref.~\cite{LHCb-PAPER-2026-046} for the definition of the ratio) obtained using the SM BGL fit results (black), compared with lattice determinations from HPQCD~\cite{Harrison:2023dzh}, Fermilab--MILC~\cite{FermilabLattice:2021cdg} and JLQCD~\cite{Aoki:2023qpa}, and Belle~\cite{Belle:2023bwv} and Belle~II~\cite{Belle-II:2023okj} results. The uncertainty bands are derived using the uncertainties and total correlations from Table~\ref{tab:results}, Belle~\cite{Belle:2023bwv} and Belle~II~\cite{Belle-II:2023okj}.}
  \label{fig:results-formfactors-comparison-R2}
\end{figure}

The BGL form-factor parameters, measured under SM assumption, are presented in Table~\ref{tab:results}. In Fig.~\ref{fig:results-formfactors-comparison-R2} these are compared with lattice calculations by the HPQCD~\cite{Harrison:2023dzh}, Fermilab--MILC~\cite{FermilabLattice:2021cdg} and JLQCD~\cite{Aoki:2023qpa} collaborations, and the Belle and Belle~II measurements from Refs.~\cite{Belle:2023bwv,Belle-II:2023okj}. Overall compatibility is seen with Fermilab--MILC and JLQCD while visible differences are present with HPQCD. This measurement of the hadronic form factors provides new insight into the discrepancies between lattice QCD predictions and experimental measurements. The numerical values, and full correlation matrices of the measured parameters are available on \texttt{HEPData}~\cite{hepdata}. 

\begin{table}[h]
\centering
\caption{Measured values for NP WCs and the SM BGL form-factor parameters. The quoted uncertainties are statistical and systematic.}
\label{tab:results}
\renewcommand{\arraystretch}{1.15}
\begin{tabular}{l c}
\multicolumn{2}{@{} c}{SM BGL fit}\\
\hline
    $a_0$  & \phm 0.026 $\pm$ 0.001 $\pm$ 0.002 \\ 
    $a_1$  & $-0.039$ $\pm$ 0.022 $\pm$ 0.028 \\ 
    $b_1$  & $-0.008$ $\pm$ 0.004 $\pm$ 0.031 \\  
    $c_1$  & $-0.001$ $\pm$ 0.001 $\pm$ 0.005 \\  
    $c_2$  & \phm 0.019 $\pm$ 0.026 $\pm$ 0.027 \\  
\hline 			
\multicolumn{2}{@{} c}{Single WC fits}\\
\hline
$\Real(S_{LL})$ &  \phm 0.200 $\pm$ 0.100 $\pm$ 0.123 \\  
$\Imag(S_{LL})$ &  \phm 0.000 $\pm$ 0.200 $\pm$ 0.091 \\ [1.0ex] 
\hline
$\Real(V_{RL})$ &  \phm 0.000 $\pm$ 0.008 $\pm$ 0.010 \\  
$\Imag(V_{RL})$ &  \phm 0.005 $\pm$ 0.013 $\pm$ 0.012 \\ [1.0ex] 
\hline
$\Real(T_{LL})$ &  \phm 0.020 $\pm$ 0.008 $\pm$ 0.007 \\ 
$\Imag(T_{LL})$ &  \phm 0.000 \hphantom{a$^+$}$^{+0.014}_{-0.016}$ $\pm$ 0.001 \\ [1.0ex] 
\hline
\multicolumn{2}{@{} c}{Multiple \Real WC fit}\\
\hline
    \\ [-2.6ex]
$\Real(S_{LL})$ &  \phm 0.028  \hphantom{a$^+$}$^{+0.162}_{-0.126}$ $\pm$ 0.176  \\  
$\Real(V_{RL})$ &   $-0.001$ $\pm$ 0.008 $\pm$ 0.009  \\  
$\Real(T_{LL})$ &   \phm 0.020 \hphantom{a$^+$}$^{+0.006}_{-0.009}$ $\pm$ 0.007  \\  [1.0ex] 
\hline
\multicolumn{2}{@{} c}{Multiple WC fit}\\
\hline
    \\ [-2.6ex]
$\Real(C_P)$ &  \phm 0.048 \hphantom{a$^+$}$^{+0.123}_{-0.147}$  $\pm$ 0.144  \\  
$\Imag(C_P)$ &  \phm 0.082 \hphantom{a$^+$}$^{+0.118}_{-0.128}$  $\pm$ 0.127   \\[0.7ex]  
$\Real(V_{RL})$ &   \phm 0.000 $\pm$ 0.008 $\pm$ 0.010  \\  
$\Imag(V_{RL})$ &   \phm 0.009 $\pm$ 0.013 $\pm$ 0.013 \\  [0.7ex]
$\Real(T_{LL})$ &  \phm 0.019 \hphantom{a$^+$}$^{+0.006}_{-0.007}$ $\pm$ 0.011  \\ [1.0ex] 
\hline
\end{tabular}
\end{table}

\section*{Acknowledgments}
%
%
We express our gratitude to our colleagues in the CERN
accelerator departments for the excellent performance of the LHC. We
thank the technical and administrative staff at the LHCb
institutes.
We acknowledge support from CERN and from the national agencies:
ARC (Australia);
CAPES, CNPq, FAPERJ and FINEP (Brazil); 
MOST and NSFC (China); 
CNRS/IN2P3 and CEA (France);  
BMFTR, DFG and MPG (Germany);
NKFIH (Hungary);              
INFN (Italy); 
NWO (Netherlands); 
MNiSW and NCN (Poland); 
MEC/IFA (Romania); 
MICIU and AEI (Spain);
SNSF and SER (Switzerland); 
NASU (Ukraine); 
STFC (United Kingdom); 
DOE NP and NSF (USA).
We acknowledge the computing resources that are provided by ARDC (Australia), 
CBPF (Brazil),
CERN, 
IHEP and LZU (China),
IN2P3 (France), 
KIT and DESY (Germany), 
INFN (Italy), 
SURF (Netherlands),
Polish WLCG (Poland),
IFIN-HH (Romania), 
PIC (Spain), CSCS (Switzerland), 
GridPP (United Kingdom),
and NSF (USA).  
We are indebted to the communities behind the multiple open-source
software packages on which we depend.
Individual groups or members have received support from
RTP (Australia), 
FWO Odysseus grant G0ASD25N (Belgium), 
Key Research Program of Frontier Sciences of CAS, CAS PIFI, CAS CCEPP (China); 
Minciencias (Colombia);
EPLANET, Marie Sk\l{}odowska-Curie Actions, ERC and NextGenerationEU (European Union);
A*MIDEX, ANR, IPhU and Labex P2IO, and R\'{e}gion Auvergne-Rh\^{o}ne-Alpes (France);
Alexander-von-Humboldt Foundation (Germany);
ICSC (Italy); 
Severo Ochoa and Mar\'ia de Maeztu Units of Excellence, GVA, XuntaGal, GENCAT, InTalent-Inditex and Prog.~Atracci\'on Talento CM (Spain);
the Leverhulme Trust, the Royal Society and UKRI (United Kingdom).




\addcontentsline{toc}{section}{References}
\bibliographystyle{LHCb/LHCb}
\bibliography{main,LHCb/standard,LHCb/LHCb-PAPER,LHCb/LHCb-CONF,LHCb/LHCb-DP,LHCb/LHCb-TDR, LHCb/main}

\newpage

\newpage
\centerline
{\large\bf LHCb collaboration}
\begin
{flushleft}
\small
R.~Aaij$^{41}$\lhcborcid{0000-0003-0533-1952},
M.~Abdelfatah$^{73}$,
A.S.W.~Abdelmotteleb$^{61}$\lhcborcid{0000-0001-7905-0542},
C.~Abellan~Beteta$^{55}$\lhcborcid{0009-0009-0869-6798},
F.~Abudin\'en$^{63}$\lhcborcid{0000-0002-6737-3528},
T.~Ackernley$^{65}$\lhcborcid{0000-0002-5951-3498},
A.A.~Adefisoye$^{73}$\lhcborcid{0000-0003-2448-1550},
B.~Adeva$^{51}$\lhcborcid{0000-0001-9756-3712},
M.~Adinolfi$^{59}$\lhcborcid{0000-0002-1326-1264},
P.~Adlarson$^{89,46}$\lhcborcid{0000-0001-6280-3851}
% ...

{\footnotesize \it

% ...
$^{41}$Nikhef National Institute for Subatomic Physics, Amsterdam, Netherlands\\
% ...
$^{46}$National Center for Nuclear Research (NCBJ), Warsaw, Poland\\
% ...
$^{51}$Instituto Galego de F{\'\i}sica de Altas Enerx{\'\i}as (IGFAE), Universidade de Santiago de Compostela, Santiago de Compostela, Spain\\
% ...
$^{55}$Physik-Institut, Universit{\"a}t Z{\"u}rich, Z{\"u}rich, Switzerland\\
% ...
$^{59}$H.H. Wills Physics Laboratory, University of Bristol, Bristol, United Kingdom\\
% ...
$^{61}$Department of Physics, University of Warwick, Coventry, United Kingdom\\
% ...
$^{63}$School of Physics and Astronomy, University of Edinburgh, Edinburgh, United Kingdom\\
$^{64}$School of Physics and Astronomy, University of Glasgow, Glasgow, United Kingdom\\
$^{65}$Oliver Lodge Laboratory, University of Liverpool, Liverpool, United Kingdom\\
% ...
$^{73}$Syracuse University, Syracuse, NY, United States\\
% ...
$^{89}$Department of Physics and Astronomy, Uppsala University, Uppsala, Sweden, associated to $^{64}$\\
% ...
}
\end{flushleft}




\end{document}